\documentclass[journal]{IEEEtran}

\usepackage{amsmath,graphics,amssymb,epsfig,subfigure,color,cite}

\usepackage{amsthm}
\theoremstyle{plain}
\newtheoremstyle{mystyle}
  {0mm}
  {0mm}
  {}
  {4mm}
  {\bfseries}
  {:}
  { }
  {\thmname{#1}\thmnumber{ #2}\thmnote{ (#3)}}
\theoremstyle{mystyle}

\usepackage{array}
\usepackage{multirow}
\usepackage{enumerate}
\usepackage{amsmath}
\usepackage{amssymb}

\usepackage{algorithm}
\usepackage{algpseudocode}
\usepackage{bm}
\usepackage{float}
\usepackage{placeins} 
\usepackage{makecell}
\usepackage[right=0.625in, left=0.625in, top=0.7in, bottom=1.1in]{geometry}

\usepackage{setspace}
\usepackage{xcolor}
\definecolor{darkred}{RGB}{230,0,0}
\definecolor{darkgreen}{RGB}{0,130,0}
\definecolor{darkblue}{RGB}{0,0,200}

\usepackage{bbm}
\usepackage{bigints}
\usepackage{adjustbox}

\usepackage{booktabs}
\usepackage{multirow}
\usepackage{graphicx}

\floatname{algorithm}{Algorithm}

\usepackage{enumitem}

\makeatletter
\newcommand{\vast}{\bBigg@{4.5}}
\newcommand{\Vast}{\bBigg@{7.5}}
\makeatother

\begin{document}
\title{\fontsize{20}{26}\selectfont
IC-TokComm: Coordinating Importance and Context for Wireless Image Token Communication
}

\author{Junyong Shin, Jinsung Park, Seung-Woo Ko, Jihong Park, and Yo-Seb Jeon
	    \thanks{Junyong Shin, Jinsung Park, and Yo-Seb Jeon are with the Department of Electrical Engineering, POSTECH, Pohang, Gyeongbuk 37673, South Korea (e-mail: \{sjyong, jinsung,  yoseb.jeon\}@postech.ac.kr).}
        \thanks{Seung-Woo Ko is with the Department of Smart Mobility Engineering, Inha University, Incheon 22212, South Korea (e-mail: swko@inha.ac.kr).}
        \thanks{Jihong Park is with the Information Systems Technology and Design Pillar, Singapore University of Technology and Design, Singapore 487372 (email: jihong\_park@sutd.edu.sg).}
        \vspace{-6mm} 
        }
	\vspace{-2mm}	
	
	\maketitle
	\vspace{-14mm}

\begin{abstract}
Uniform error protection overlooks token-wise differences in task contribution, while context-agnostic decoding leaves inter-token dependencies unexploited. This paper proposes IC-TokComm, a wireless image token communication framework that coordinates importance-aware protection with context-aware reception. Tokens are ordered by importance to provide a common sequence for grouping and autoregressive conditioning, so estimates of more strongly protected tokens can serve as more reliable context for recovering others. At the transmitter, token grouping is formulated to minimize the total coded-bit length under importance-dependent protection requirements. A finite-blocklength model guides adaptive grouping and low-density parity-check (LDPC) code-rate allocation. The resulting groups also define the decoding and error-checking units at the receiver. An autoregressive model supplies token-level contextual priors, which are incorporated into LDPC belief propagation through extrinsic message exchange. Groupwise cyclic redundancy checks govern acceptance of decoded groups, context updates for unresolved groups, and token selection for reconstruction. Simulations on the ImageNet-1k validation set demonstrate improved tradeoffs among reconstruction Fr\'echet inception distance, token error rate, and coded-bit overhead relative to the considered baselines.
\end{abstract}


\section{Introduction}
\label{sec:introduction}

Recent advances in artificial intelligence (AI), particularly the adoption of Transformer architectures~\cite{attention}, have expanded the use of token-based processing from language to other data modalities, including images~\cite{TokComm_crossmodal}. In this approach, data are represented as sequences of tokens, which serve as the basic units of representation processed by a model.
The need to support AI applications over wireless networks has motivated discussions of token-based traffic models and service requirements in 6G radio evaluation~\cite{3GPP}. When data acquisition and model processing take place at different wireless nodes, token representations can serve as the information exchanged between them. This perspective motivates \emph{token communication}, in which the transmission and recovery of tokens are designed to support the receiving application's reconstruction or inference task~\cite{TokComm_crossmodal,3GPP,ToDMA, Ada-TokenCom}.

For wireless image transmission, an image tokenizer produces a sequence of token representations, and a corresponding image decoder reconstructs the image from the recovered sequence. This work focuses on wireless image token communication using discrete token representations~\cite{onedpiece}, whose vocabulary indices are expressed as bits for channel coding and modulation. Two properties of these representations are particularly relevant to their protection and recovery: token importance and context.

\begin{figure}[t]
\centering
\includegraphics[width=0.7\columnwidth]{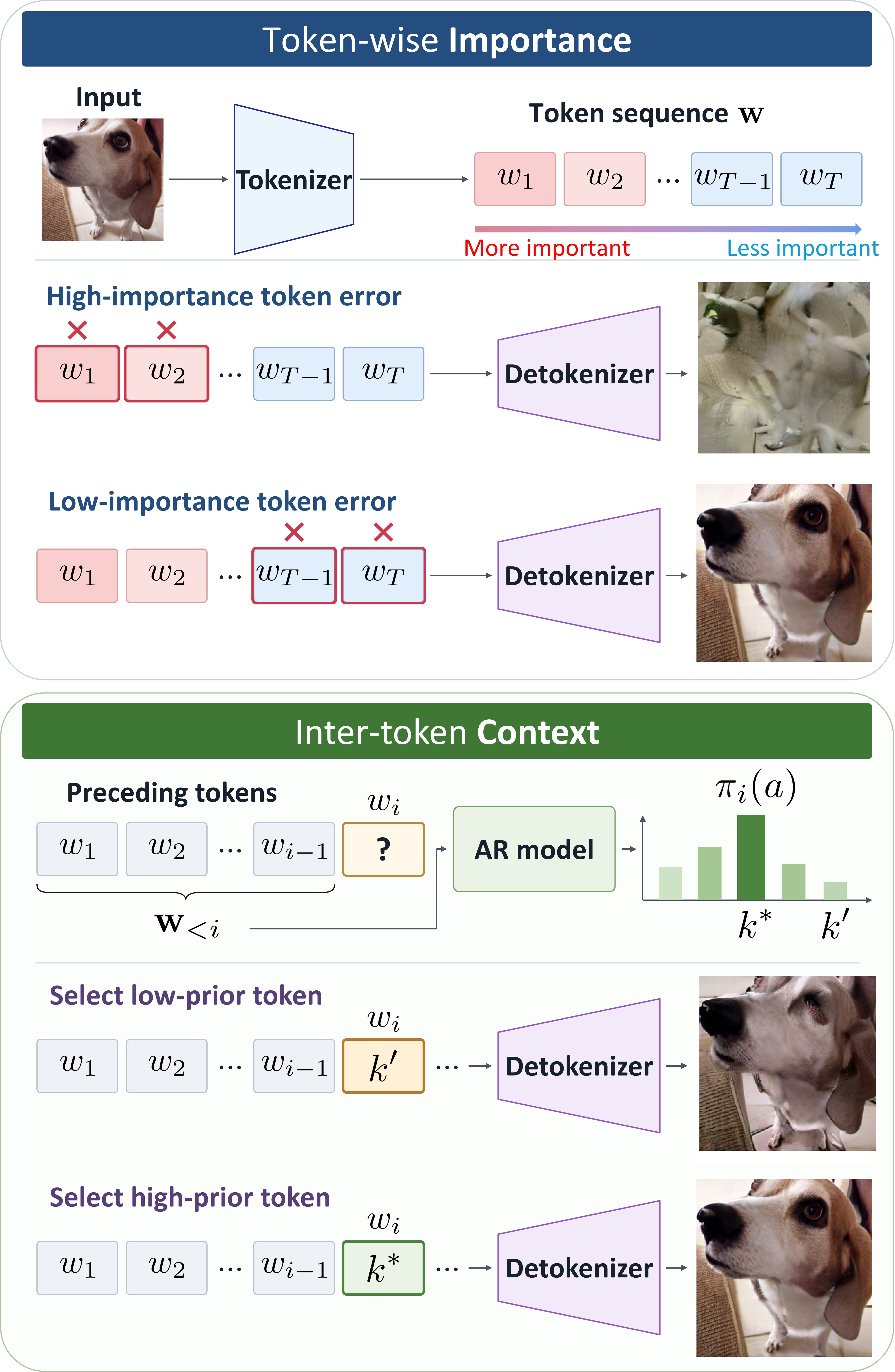}
\caption{Illustration of token-wise importance and inter-token
context in wireless image token communication. Token errors
have unequal impacts on image reconstruction, while preceding
tokens provide contextual information for estimating the
current token.}
\vspace{-3mm}
\label{Fig:motivation_illustration}
\vspace{-3mm}
\end{figure}

\emph{Token importance} is a token-wise metric that characterizes
the contribution of an individual token to the performance of
the target task.
In the image-reconstruction example of Fig.~\ref{Fig:motivation_illustration}, an error in a more important
token can cause greater degradation than an error in a less important
token.
These unequal error consequences motivate unequal error
protection (UEP), which assigns stronger protection, for example through
additional coding redundancy, to tokens whose errors have a greater
impact on task performance~\cite{UEP_Seonjung,TokComm_UEP}.
Importance
therefore guides the distribution of transmission resources across
tokens.

In contrast to token importance, \emph{context} describes inter-token relationships, where the value of one token
provides information about the likely value of another token.
As illustrated in Fig.~\ref{Fig:motivation_illustration}, information from other tokens
helps distinguish candidate values that are difficult to separate using
the channel observation alone. A \emph{contextual prior} expresses this
information as the conditional probability distribution of a target
token given the values of the other tokens used as
context~\cite{LLM-SC,ContextTokComm}. One effective approach to modeling
this prior is to use an autoregressive (AR) model, which conditions each
target token on the tokens preceding it in a specified sequence order\cite{Ada-TokenCom}.
During reception, the contextual prior complements channel observations
by assigning higher probabilities to token values that are consistent
with the available context, thereby helping resolve uncertain token
decisions. Since the receiver (Rx) forms this context from token
estimates, the benefit depends on their reliability.

Importance and context are connected through token reliability. An error can degrade reconstruction directly and, if that token is reused as context, also distort the probabilities assigned to other tokens. Protecting important tokens can improve both reconstruction and the reliability of contextual inference, while contextual information can help resolve errors that remain after channel decoding. Coordinating the two operations requires linking the protection given to tokens with the way their estimates are used during reception.

\begin{figure*}[t]
\centering
\vspace{-2mm}
\includegraphics[width=1.75\columnwidth]{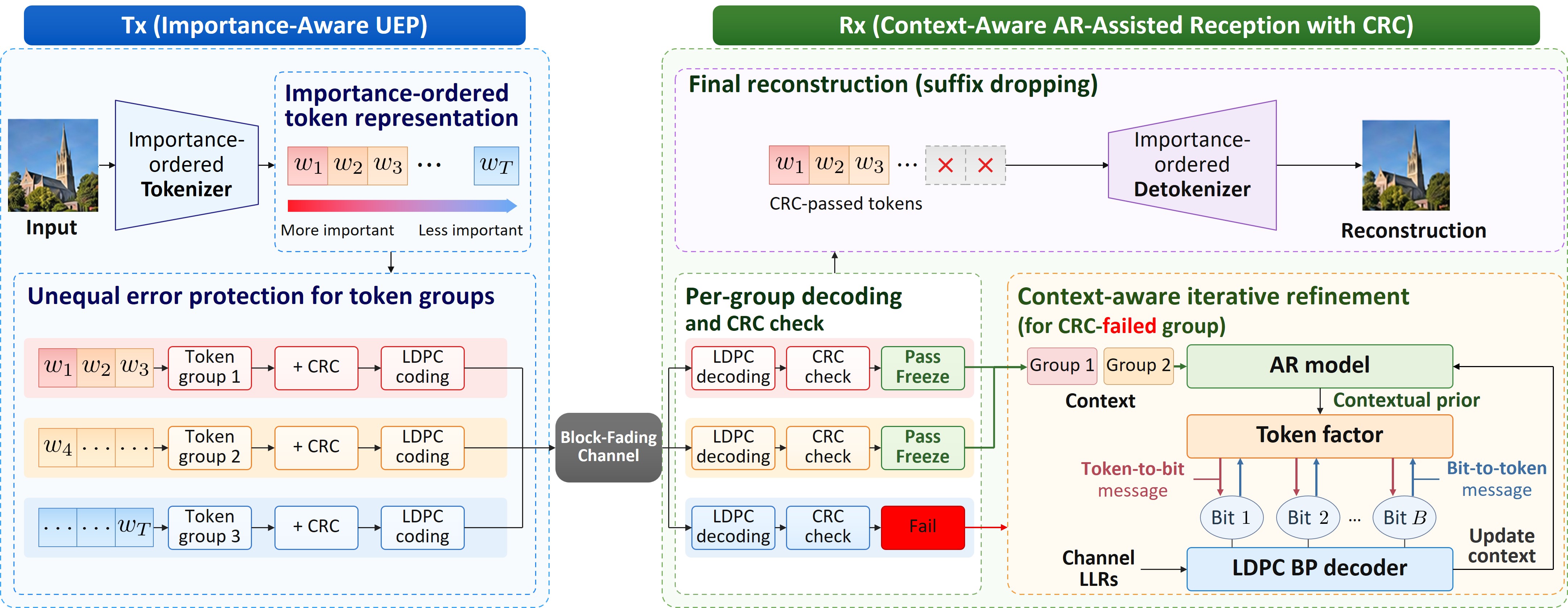} 
\caption{Illustration of the proposed IC-TokComm framework. A shared importance-ordered token representation coordinates importance-aware protection, AR conditioning, and CRC-guided reconstruction.}
\label{Fig: overall illustration}
\vspace{-3mm}
\end{figure*}

In this work, we propose IC-TokComm, a wireless image token communication framework that coordinates importance-aware protection at the transmitter (Tx) with context-aware reception at the Rx, as illustrated in Fig.~\ref{Fig: overall illustration}.
Here, \emph{coordination} means using a common importance order and its coding groups to connect protection decisions with contextual inference.
The tokenizer output is explicitly reordered by importance. This order guides grouping and protection at the Tx and defines the AR conditioning sequence at the Rx.
Consequently, estimates of tokens assigned stronger protection can serve as more reliable context for subsequent token decisions.
The groups and channel codes selected by the Tx also specify the channel-decoding and error-checking units at the Rx. The Rx then uses contextual priors to refine uncertain token estimates within those groups.

\subsection{Related Work}
\label{subsec:intro_related_works}

End-to-end (E2E) joint source--channel coding (JSCC) learns a transmission mapping and a receiver jointly for a reconstruction or task objective. DeepJSCC~\cite{DeepJSCC}, for example, maps images to channel symbols through a neural encoder and reconstructs them using a jointly trained decoder. However, models optimized for particular channel and resource configurations can require retraining or multiple stored models under changing conditions, limiting flexibility and increasing storage requirements, as studied in~\cite{ESC-MVQ}.

To improve adaptability beyond a fixed transmission configuration, another line of research considers the importance of tokens or latent features when allocating communication resources. For example, attention scores \cite{attention} are used to select image patches in~\cite{attention_Jiwoong} and allocate quantization bits in~\cite{attention_Joohyuk}. Importance ordering can also be induced during representation learning by assigning different drop probabilities to individual representation elements, thereby differentiating their roles in the target task~\cite{nested dropout,matryoshka}.
The method in~\cite{UEP_importance_ordering} exploits such an order for feature selection, modulation, and power allocation.
However, these designs do not explicitly address channel coding and thus do not specify how to form coding blocks and allocate redundancy to meet different protection requirements.

The channel-coded UEP scheme in~\cite{UEP_Seonjung} uses learned bit-flip probabilities as protection targets for bit grouping and redundancy allocation.
For discrete image tokens, TokenCom-UEP~\cite{TokComm_UEP} matches expanding-window fountain coding to token importance and restores unrecovered tokens using multimodal context. Its contextual restoration, however, follows erasure decoding and does not feed contextual information back to the channel decoder. To incorporate context into decisions based on noisy received symbols, contextual priors can be combined with channel likelihoods.

LLM-SC~\cite{LLM-SC}, for example, combines pretrained AR-based contextual priors with channel likelihoods for token detection. In~\cite{ContextTokComm}, a masked language model (MLM) supplies contextual priors for both iterative token detection and token masking.
Detection combines these priors with channel observations, while masking concentrates transmission power on less predictable tokens.
These methods show how contextual priors can resolve uncertain token values, but they operate without an explicit channel coding. Extending this benefit to coded transmission therefore requires an interface between token-level contextual priors and the soft information used by the channel decoder.

For channel-coded transmission, the method in~\cite{Semantic_Iter_Coding} combines low-density parity-check (LDPC) decoding~\cite{LDPC} with dedicated neural modules that refine soft information, requiring additional learned decoding components. ICL-SEC~\cite{ICL-SEC} converts MLM word probabilities into extrinsic bit priors and fixes the priors of words confirmed according to their estimated reliability. These methods incorporate contextual priors into channel decoding to improve token recovery. However, they do not allocate channel-coding redundancy according to the importance of the transmitted information.

IC-TokComm addresses the remaining problem of linking importance-dependent protection to contextual decoding. With an existing image tokenizer and a fixed AR model, the Tx adapts grouping and code rates to the token protection requirements and channel condition. Contextual priors are incorporated into soft LDPC decoding through a token-to-bit interface. Groupwise cyclic redundancy check (CRC) results then determine which estimates are accepted and which groups require further context updates.

\subsection{Contributions and Paper Organization}
\label{subsec:intro_contributions}

Building on the representation and channel-protection principles above, the main contributions of IC-TokComm, illustrated in Fig.~\ref{Fig: overall illustration}, are summarized as follows.

\begin{itemize}
\item \emph{Coordinated token communication framework:}
We propose IC-TokComm, which coordinates token-wise
importance-aware protection with context-aware reception
that exploits inter-token dependencies. A common importance
order connects the protection assigned to individual tokens
with the contextual information used for subsequent token
decisions. This coordination allows reliable estimates of
more important tokens to assist the recovery of other tokens.

\item 
\emph{Importance-aware token transmission:}
We adapt importance-aware grouping to discrete token payloads and select channel-code configurations according to the token protection requirements and channel condition. The grouping balances differentiated protection against the coding efficiency of longer blocks while preserving the common token order. The resulting groups and code configurations define the channel-decoding units used by the Rx.

\item 
\emph{Context-aware iterative token reception:}
Given these groups and code configurations, we develop an AR-assisted token reception that combines contextual token probabilities with channel-decoding information along the same token order. Groupwise error detection guides context refinement and reconstruction. For unresolved groups, the context update avoids directly reusing prior-influenced decoding decisions as new context.

\item 
\emph{Experimental validation:}
Simulations on the ImageNet-1k validation set~\cite{ImageNet} evaluate reconstruction Fr\'echet inception distance (rFID)~\cite{FID}, token error rate (TER)~\cite{ToDMA,ContextTokComm}, and transmission overhead. The results demonstrate improved reconstruction--overhead tradeoffs relative to the considered baselines, and ablation studies quantify the effects of token grouping and contextual reception.
\end{itemize}

The remainder of this paper is organized as follows. Section~\ref{Sec: System Model} presents the system model. Section~\ref{sec:importance_uep} develops importance-aware token grouping and UEP. Section~\ref{sec:context_reception} presents context-aware AR-assisted token reception with CRC. Section~\ref{sec:simulation_results} reports simulation results, and Section~\ref{sec:conclusion} concludes the paper.

\section{System Model}
\label{Sec: System Model}
\label{subsec:wireless_system}
We consider a point-to-point wireless communication scenario in which the Tx conveys an image to the Rx through a sequence of discrete image tokens. Let \(\mathbf{x}\in\mathbb{R}^{H\times W\times C}\) denote an input image, where \(H\), \(W\), and \(C\) represent its height, width, and number of channels, respectively.
The Tx first employs an image tokenizer whose output is arranged according to a fixed importance order \cite{onedpiece}:
\begin{align}
\mathbf w
&=\mathcal{T}(\mathbf{x})
=[w_1,\ldots,w_T]\in\mathcal{V}^{T},
\label{eq:tokenization}
\end{align}
where \(w_i\) denotes the token index at position \(i\) in the importance-ordered sequence, \(T\) is the number of tokens, and \(\mathcal V=\{0,\ldots,V-1\}\) is the token vocabulary of size \(V\).
The image tokenizer \(\mathcal{T}\) incorporates the importance-order mapping. The same fixed order is used throughout transmission and reception, and the corresponding demapping is included in the image detokenizer. The construction of the importance order is described in Sec.~\ref{subsec:importance_ordering}.
For digital transmission, each token index is represented in binary form.
We consider a vocabulary of size \(V=2^B\), such that each token index has a unique \(B\)-bit representation. The binary representation of the token index \(w_i\) is given by
\begin{align}
\mathbf{b}(w_i)
=
[b_1(w_i),\ldots,b_B(w_i)]^{\mathsf T}
\in\{0,1\}^{B},    
\end{align}
where \(b_j(w_i)\) is the \(j\)-th bit of this representation.
These binary representations allow conventional channel coding and modulation to be applied to the token sequence.

For channel coding, the importance-ordered token sequence \(\mathbf w\) is partitioned into \(G\) nonoverlapping groups, each containing tokens at consecutive positions in the sequence.
Specifically, let $\mathcal{I}_g$ denote the set of token positions assigned to group \(g\):
\begin{align}\label{eq:token_groups}
    \mathcal{I}_g
=
\{t_{g-1}+1,\ldots,t_g\},
\ 
0=t_0<t_1<\cdots<t_G=T.
\end{align}
Here, \(t_g\) is the last token position in group \(g\). The binary vectors \(\mathbf b(w_i)\), \(i\in\mathcal I_g\), are concatenated in sequence order to form a payload vector \(\mathbf b_g\) of length \(B|\mathcal I_g|\). This vector contains the uncoded token bits of group \(g\), before CRC bits are appended.
The details of token grouping and code-rate allocation are presented in Sec.~\ref{sec:importance_uep}.

To support blockwise error detection at the Rx, a CRC of length \(B_{\mathrm{crc}}\) is appended to each payload. The resulting information vector is then encoded using an LDPC code as follows:
\begin{align}
\mathbf{u}_g
&=
\big[
\mathbf{b}_g^{\mathsf T},
\operatorname{CRC}(\mathbf{b}_g)^{\mathsf T}
\big]^{\mathsf T}
\in\{0,1\}^{k_g},\\
\mathbf{c}_g
&=
\mathcal{E}_g(\mathbf{u}_g)
\in\{0,1\}^{n_g},
\end{align}
where \(k_g=B|\mathcal{I}_g|+B_{\mathrm{crc}}\), \(\mathcal{E}_g\) denotes the channel encoder for the \(g\)-th group, and \(n_g\) is the coded-bit length. The corresponding code rate is defined as \(r_g=k_g/n_g\).
When \(r_g=1\), the LDPC encoding operation is bypassed and the CRC-augmented information bits are transmitted directly.
The group-wise formulation includes single-block coding when \(G=1\).
The coded bits in each group are mapped to a symbol sequence \(\mathbf{s}_g=[s_{g,1},\ldots,s_{g,\lceil n_g/m\rceil }]^{\mathsf T}\) using \(2^m\)-ary quadrature amplitude modulation (QAM), where \(m\) is the number of bits per symbol.

We consider a Rayleigh block-fading channel in which all symbols associated with one image experience the same fading coefficient \cite{Blockfading}. The received signal for the \(k\)-th symbol of the \(g\)-th group is modeled as
\begin{align}\label{eq: block-fading}
y_{g,k}
=
\sqrt{P}hs_{g,k}+\zeta_{g,k},
\ 
k\in\{1,\ldots,\lceil n_g/m\rceil\},
\end{align}
where \(P\) is the symbol-power, \(h\sim\mathcal{CN}(0,1)\) is the complex fading coefficient, and \(\zeta_{g,k}\sim\mathcal{CN}(0,\sigma^2)\) is an additive white Gaussian noise.
Under this channel model, the average and instantaneous signal-to-noise ratios (SNRs) are expressed as $\bar{\gamma}=P/\sigma^2$ and $\gamma=|h|^2\bar{\gamma}$, respectively.
We assume that perfect channel state information is available at the Rx. When the grouping and coding configuration is adapted to the instantaneous channel condition, the corresponding SNR is also assumed to be available at the Tx.

Upon receiving the symbols, the Rx first computes bit-wise channel log-likelihood ratios (LLRs). Let \(\mathcal{S}_j^{(b)}\subset\mathcal{S}\) denote the subset of constellation points whose \(j\)-th binary label equals \(b\). Using equiprobable constellation labels in the demapper, the channel LLR for the \(j\)-th bit of \(y_{g,k}\) is given by
\begin{align}\label{eq: bit LLR}
\lambda_{g,k,j}^{\mathrm{ch}}
=
\log
\frac{
\sum_{s\in\mathcal{S}_j^{(1)}}
\exp\!\left(
-{|y_{g,k}-\sqrt{P}hs|^2}/{\sigma^2}
\right)
}{
\sum_{s\in\mathcal{S}_j^{(0)}}
\exp\!\left(
-{|y_{g,k}-\sqrt{P}hs|^2}/{\sigma^2}
\right)
}.
\end{align}
For notational convenience, we also index the channel LLRs by the coded-bit position within each group. Under the consecutive bit-to-symbol mapping, the \(j\)-th label bit of the \(k\)-th QAM symbol corresponds to coded-bit position \(q=(k-1)m+j\). Accordingly, we use the equivalent expression as
\begin{align}\label{eq: bit LLR2}
    \lambda_{g,q}^{\mathrm{ch}}
\triangleq
\lambda_{g,k,j}^{\mathrm{ch}},
\  q\leq n_g,
\end{align}
where the two-index notation identifies the group and coded-bit position, respectively.

The channel LLRs belonging to each group are supplied to its LDPC decoder. In a conventional decoder, belief propagation (BP) combines these LLRs with the parity-check constraints to obtain soft estimates of the information bits.
For the token at position $i\in\mathcal I_g$, let $\lambda_{i,j}^{(0)}$ denote the resulting BP output LLR for its $j$-th payload bit $b_j(w_i)$.
To compare token candidates using the bit-wise outputs of the channel decoder, we define a {\em prior-free} token score for candidate $a\in\mathcal V$ as follows:
\begin{equation}
\label{eq:prior_free_token_score}
S_i^{(0)}(a)
\triangleq
\sum_{j=1}^{B} b_j(a)\lambda_{i,j}^{(0)},
\end{equation}
where the candidate-independent terms associated with the bit marginals are omitted in \eqref{eq:prior_free_token_score}. For an uncoded group with $r_g=1$, $\lambda_{i,j}^{(0)}$ is given directly by the corresponding demapper soft information. Although $S_i^{(0)}(a)$ is obtained after channel demapping,
it does not contain the token-level contextual prior. We therefore use it as a \emph{prior-free} token score. The corresponding prior-free token decision is formulated as follows:
\begin{equation}
\label{eq:prior_free_token_decision}
\hat w_i^{(0)}
=
\underset{a\in\mathcal V}{\arg\!\max}\; S_i^{(0)}(a).
\end{equation}
After channel decoding, the payload bits are mapped back to token estimates \(\hat{\mathbf{w}}=[\hat w_1,\ldots,\hat w_T]\) in the importance order. The image is then reconstructed as
\begin{align}\label{eq: reconstruction}
\hat{\mathbf{x}}
=
\mathcal{D}(\hat{\mathbf{w}}),
\end{align}
where \(\mathcal D\) denotes the image detokenizer together with the corresponding importance-order demapping, and \(\hat{\mathbf x}\) denotes the reconstructed image.


\section{Importance-Aware UEP for Token Transmission}
\label{sec:importance_uep}

In the equal error protection (EEP) configuration, the complete token payload is encoded into a single
LDPC block. Partitioning the sequence permits different protection
levels, but excessively short blocks can reduce coding gain. We
therefore select the groups and code rates according to the token
protection requirements and channel condition, balancing differentiated
protection against the coding efficiency of longer blocks. The resulting
configuration also specifies the channel-decoding and CRC-checking units
used by the Rx in Sec.~\ref{sec:context_reception}.

We first specify the importance-order mapping for an existing token
representation (Sec.~\ref{subsec:importance_ordering}). Its ordered
marginal drop-probability profile provides a guideline for token
protection targets and a grouping problem that minimizes the coded-bit
length required to meet them (Sec.~\ref{subsec:uep4_problem}). A
finite-blocklength model estimates the coded length of each token group
(Sec.~\ref{subsec:uep4_cost}) and guides adaptive grouping under practical
channel-coding constraints (Sec.~\ref{subsec:uep4_merging}).

\subsection{Importance-Ordered Token Representation}
\label{subsec:importance_ordering}
To specify the importance-order mapping included in \(\mathcal T\), let $\bar{\mathbf w}$ denote the output of the underlying tokenizer \(\bar{\mathcal T}\) before reordering, which is formulated as
\begin{align}
\bar{\mathbf w}
&=\bar{\mathcal T}(\mathbf x)
=[\bar w_1,\ldots,\bar w_T]\in\mathcal V^T.
\label{eq:native_token_sequence}
\end{align}
During representation learning, a random masking procedure may omit token positions to encourage them to play different roles in the learned representation. For each original token position \(j\), let \(\bar M_j\in\{0,1\}\) indicate whether the corresponding token \(\bar w_j\) is retained. We define its \emph{marginal drop probability} \(\bar p_j\) as the probability that this position is omitted during training:
\begin{align}
\bar p_j
\triangleq
\Pr(\bar M_j=0),
\qquad j\in\{1,\ldots,T\}.
\label{eq:native_drop_probability}
\end{align}
Here, marginal refers to the drop probability of an
individual position, irrespective of the masking outcomes
at other positions.
Assigning different drop probabilities across representation elements can differentiate their roles in the learned task, as motivated
by ordered-representation learning approaches
\cite{nested dropout,matryoshka}.
Since a smaller drop probability indicates that a token
is retained more frequently during training, the marginal
drop probabilities provide a basis for ordering the token
positions according to their learned roles in the
representation.

We explicitly construct the importance order after tokenizer training. Let \(\kappa\) be a fixed permutation of \(\{1,\ldots,T\}\) satisfying follows:
\begin{align}
\bar p_{\kappa(1)}
\leq
\bar p_{\kappa(2)}
\leq
\cdots
\leq
\bar p_{\kappa(T)}.
\label{eq:importance_order_permutation}
\end{align}
The importance-ordered token sequence and its ordered marginal drop profile are then defined as
\begin{align}
w_i
\triangleq
\bar w_{\kappa(i)},\ \ 
p_i
\triangleq
\bar p_{\kappa(i)},
\ \  i\in \{1,\ldots,T\},
\label{eq:importance_ordered_profile}
\end{align}
which gives follows:
\begin{align}
0\leq p_1\leq p_2\leq\cdots\leq p_T<1.
\label{eq:ordered_drop_probability}
\end{align}
Thus, \(i\) specifies a position in the importance-ordered sequence, while \(\kappa(i)\) specifies the corresponding position in the tokenizer output before reordering.

A token with a smaller marginal drop probability is retained more frequently during representation learning and is encouraged to play a larger role in the learned task.
We refer to the resulting fixed organization as \emph{importance ordering}. Equivalently, the tokenizer in \eqref{eq:tokenization} can be written as \(\mathcal T=\mathcal P_{\kappa}\circ\bar{\mathcal T}\), where \(\mathcal P_{\kappa}\) applies the permutation in \eqref{eq:importance_order_permutation}; the image detokenizer includes the corresponding inverse mapping. This order is used consistently for token grouping, AR-model design, and all subsequent communication operations.

\subsection{Protection Targets and Problem Formulation}
\label{subsec:uep4_problem}

To apply unequal protection to the importance-ordered tokens, we first determine how strongly each token should be protected. We then group the reordered tokens into channel-coding blocks to meet these requirements while minimizing the total coded-bit length. Using the ordered marginal drop profile in \eqref{eq:importance_ordered_profile} as a communication-design guideline, the protection target for token $w_i$ is defined as
\begin{equation}
\label{eq:uep4_token_target}
\varepsilon_i
\triangleq
\max\{\varepsilon_{\min},p_i\},
\qquad i \in \{1,\ldots,T\},
\end{equation}
where $\varepsilon_{\min}\in(0,1)$ prevents an impractically stringent zero-error requirement. A smaller marginal drop probability produces a protection target that is no larger and therefore at least as stringent.

For a given coding group, an error in any token contained in its decoded payload implies an error of that coding block. We therefore require the block error rate (BLER) of a group to satisfy the most stringent target among its constituent tokens. Accordingly, the target BLER of group $g$ is formulated as follows:
\begin{equation}
\label{eq:uep4_group_target}
\varepsilon_g^{\mathrm{tar}}
\triangleq
\min_{i\in\mathcal I_g}\varepsilon_i.
\end{equation}
The minimum in \eqref{eq:uep4_group_target} selects the most stringent token-specific requirement in the group. Satisfying this group target therefore satisfies the protection targets of all constituent tokens.

Let $\varepsilon_{\mathrm{ch}}(k_g,n_g;\gamma)$ denote the BLER of the adopted channel code and decoder when $k_g$ information bits are encoded into $n_g$ coded bits at instantaneous SNR $\gamma$. We further denote by $\mathcal N(k_g)$ the set of coded lengths supported by the available channel-code configurations. The token-grouping problem is then formulated as follows:
\begin{align}
\text{(P1)}\quad
\underset{G,\{\mathcal I_g,n_g\}_{g=1}^{G}}{\operatorname{min}}
 &\sum_{g=1}^{G} n_g
\label{eq:uep4_problem_objective}
\\
\text{s.t.}~~\quad
&\varepsilon_{\mathrm{ch}}(k_g,n_g;\gamma)
\leq \varepsilon_g^{\mathrm{tar}},\quad \forall g,
\label{eq:uep4_problem_bler}
\\
&n_g\in\mathcal N(k_g),\quad \forall g,
\label{eq:uep4_problem_lengths}
\\
&\mathcal I_g=\{t_{g-1}+1,\ldots,t_g\},\quad \forall g,
\label{eq:uep4_problem_groups}
\\
&0=t_0<t_1<\cdots<t_G=T,
\label{eq:uep4_problem_boundaries}
\\
&G\in\{1,\ldots,T\}.
\label{eq:uep4_problem_count}
\end{align}
Here, $\forall g$ refers to $g\in\{1,\ldots,G\}$. Constraint \eqref{eq:uep4_problem_bler} enforces the target BLER of each group, while \eqref{eq:uep4_problem_lengths} restricts the coded length to a supported channel-code configuration. The boundary constraints in \eqref{eq:uep4_problem_groups}--\eqref{eq:uep4_problem_count} ensure complete and nonoverlapping coverage of the token sequence. Solving (P1) requires knowing the coded length needed for a block with a given information length and target BLER. The following subsection develops a model for this required coded length.

\subsection{Coded-Length Model for a Coding Block}
\label{subsec:uep4_cost}

We first characterize the coded length required for a generic information block, which corresponds to the token group. Consider a block containing $k$ information bits with target BLER $\varepsilon$ at instantaneous SNR $\gamma$. We use a normal-approximation-based BLER model with $2^m$-QAM to relate $k$, the coded length $n$, and $\varepsilon$.

For a uniformly selected QAM symbol $S$, let $c_j(S)$ denote its $j$-th label bit. The per-symbol bit-metric information density is formulated as follows:
\begin{equation}
\label{eq:uep4_information_density}
\imath_m(S,Y;\gamma)
=
\sum_{j=1}^{m}
\log_2
\frac{
p(Y\mid C_j=c_j(S),\gamma)
}{
p(Y\mid\gamma)
}.
\end{equation}
Here, $C_j$ denotes the corresponding random label bit, and the probabilities follow the same equiprobable QAM-label model as the demapper in \eqref{eq: bit LLR}. The mean and variance of \eqref{eq:uep4_information_density} are denoted by $C_m(\gamma)=\mathbb E[\imath_m(S,Y;\gamma)]$ and $D_m(\gamma)=\operatorname{Var}[\imath_m(S,Y;\gamma)]$, respectively. Both statistics are evaluated over the symbol and noise distributions at fixed $\gamma$.
For a block of $k$ information bits encoded into $n$ coded bits, the BLER is then approximated as follows \cite{BLER}:
\begin{equation}
\label{eq:uep4_bler_surrogate}
\widehat{\varepsilon}(k,n;\gamma)
=
Q\!\left(
\frac{(n/m)C_m(\gamma)-k}
{\sqrt{(n/m)D_m(\gamma)}}
\right),
\end{equation}
where $Q(x)\triangleq \frac{1}{\sqrt{2\pi}}\int_x^\infty \exp(-t^2/2)\,\mathrm{d}t$ is the standard Gaussian tail function.

For a given channel condition \(\gamma\) and information length \(k\), now we can determine the required coded length \(n\) by matching the BLER predicted in \eqref{eq:uep4_bler_surrogate} to the target BLER \(\varepsilon\in(0,1)\). Specifically, we set
$\widehat{\varepsilon}(k,n;\gamma)=\varepsilon, $   
and solve this equation for \(n\). Solving the above equation yields the continuous coded-length estimate as follows:
\begin{align}
n_{\mathrm{FBL}}(k,\varepsilon;\gamma)
=&\frac{m}{4[C_m(\gamma)]^2}
\Big[\sqrt{D_m(\gamma)}\,Q^{-1}(\varepsilon)
\nonumber \\
&
+\sqrt{D_m(\gamma)[Q^{-1}(\varepsilon)]^2
+4C_m(\gamma)k}\Big]^2.  \label{eq:uep4_continuous_length}
\end{align}

Let $r_{\min}$ denote the minimum allowable code rate. We constrain the coded-length estimate such that its corresponding rate lies between $r_{\min}$ and $1$. The resulting integer coded-length estimate is defined as follows:
\begin{equation}
\label{eq:uep4_required_length}
\begin{aligned}
n_{\mathrm{req}}(k,\varepsilon;\gamma)
\!=\!\min\Big\{&
\left\lceil\frac{k}{r_{\min}}\right\rceil,
\max\Big\{
k,
\left\lceil
n_{\mathrm{FBL}}(k,\varepsilon;\gamma)
\right\rceil
\Big\}\Big\}.
\end{aligned}
\end{equation}
The inner maximum prevents the estimated coded length from becoming smaller than the information length, while the outer minimum limits the redundancy to that corresponding to $r_{\min}$. The quantity in \eqref{eq:uep4_required_length} will be used in the following subsection to evaluate candidate token groups during the grouping search.

\subsection{Adaptive Token Grouping Algorithm}
\label{subsec:uep4_merging}

Directly solving (P1) requires searching over a large number of possible groupings. With \(T\) ordered tokens, each of the \(T-1\) candidate boundaries \(t_g\) between neighboring tokens can be either retained or removed, yielding \(2^{T-1}\) possible groupings before the coding configuration of each group is considered. As an alternative yet practical approach, we construct the groups progressively by merging adjacent provisional groups, which corresponds to removing their shared boundary. A merge is performed when forming a longer coding block reduces the estimated payload-protection cost while satisfying the stricter protection target of the merged group.

Although the information bits in (P1) include the CRC bits, we evaluate the merge cost using only the token payload. When two groups are merged, the resulting block requires only one set of CRC bits, which reduces the information length by \(B_{\mathrm{crc}}\) bits. Including this fixed reduction in every merge decision can make the grouping less sensitive to the coding efficiency and protection requirement of the token payloads. We therefore use the payload length to determine whether two groups should be merged. For an arbitrary candidate group \(\mathcal I\), its payload length is defined as $k'(\mathcal I)\triangleq B|\mathcal I|$. 

As explained in \eqref{eq:uep4_group_target}, the protection target of candidate group $\mathcal I$ is formulated as
\begin{equation}
\label{eq:uep4_candidate_target}
\varepsilon(\mathcal I)
\triangleq
\min_{i\in\mathcal I}\varepsilon_i.
\end{equation}
Moreover, using the coded-length model in \eqref{eq:uep4_required_length}, the payload-based grouping cost is then defined as
\begin{equation}
\label{eq:uep4_group_cost}
\nu_\gamma(\mathcal I)
\triangleq
n_{\mathrm{req}}\!\left(
k'(\mathcal I),\varepsilon(\mathcal I);\gamma
\right).
\end{equation}
Thus, $\nu_\gamma(\mathcal I)$ estimates the number of coded bits required to protect the token payload of candidate group $\mathcal I$ at its target BLER. The CRC is appended after the final group boundaries are determined and is included in the actual channel-code construction.


Practical consideration for channel coding also imposes lower and upper limits on the coding-block size. A block with too few information bits may not provide a practical operating region for the desired error protection, whereas an excessively large block increases encoding and decoding complexity, memory usage, and latency. We therefore introduce $T_{\min}$ and $T_{\max}$ as the minimum and maximum numbers of tokens allowed in a final coding block. Their corresponding payload sizes are $BT_{\min}$ and $BT_{\max}$ bits, respectively.

The grouping procedure is initialized by consolidating adjacent token positions with identical protection targets into provisional groups; positions with distinct neighboring targets remain singleton groups. This initialization preserves the importance order and avoids introducing unnecessary boundaries between positions that require the same protection level.

Consider two adjacent groups $\mathcal A$ and $\mathcal B$, where $\mathcal A$ precedes $\mathcal B$. Since the merge metric is evaluated from the token payloads, the merged payload length is calculated as $k'(\mathcal A\cup\mathcal B)=k'(\mathcal A)+k'(\mathcal B)$. The estimated coded-bit saving obtained by merging the two groups is defined as follows:
\begin{equation}
\label{eq:uep4_merge_saving}
\begin{aligned}
\Delta_\gamma(\mathcal A,\mathcal B)
={}&\nu_\gamma(\mathcal A)+\nu_\gamma(\mathcal B)
-\nu_\gamma(\mathcal A\cup\mathcal B).
\end{aligned}
\end{equation}
Because all positions in $\mathcal A$ precede those in $\mathcal B$ and the ordered targets are nondecreasing, $\varepsilon(\mathcal A)\leq\varepsilon(\mathcal B)$. The merged group therefore uses $\varepsilon(\mathcal A)$. Accordingly, \eqref{eq:uep4_merge_saving} compares the coding benefit of a longer payload with the additional redundancy required to apply this stricter target across the merged block. A positive $\Delta_\gamma$ indicates that joint coding reduces the grouping cost, whereas a negative value indicates that the two groups should remain separate.

Taking the maximum block size into account, the set of adjacent boundaries eligible for merging is formulated as follows:
\begin{equation}
\label{eq:uep4_eligible_boundaries}
\begin{aligned}
\mathcal B
=\big\{g\in\{1,\ldots,G-1\}:\;&
|\mathcal I_g|+|\mathcal I_{g+1}|\leq T_{\max},
\\
&\Delta_\gamma(\mathcal I_g,\mathcal I_{g+1})\geq0
\big\}.
\end{aligned}
\end{equation}
Among the eligible pairs, the boundary with the largest coded-bit saving is selected as follows:
\begin{equation}
\label{eq:uep4_selected_boundary}
g^\star
=
\underset{g\in\mathcal B}{\arg\!\max}
\,\Delta_\gamma(\mathcal I_g,\mathcal I_{g+1}).
\end{equation}
The selected groups are replaced by their union, the remaining groups are reindexed in token order, and $G$ is reduced by one. The procedure is repeated until no eligible boundary remains.

The resulting provisional groups are next mapped to practical code rates. Let $\mathcal R$ denote the finite set of supported nominal rates, where $\min(\mathcal R)=r_{\min}$ and $\max(\mathcal R)=1$. For provisional group $g$, the rate corresponding to its coded-length estimate is calculated as follows:
\begin{equation}
\label{eq:uep4_auxiliary_rate}
\rho_g
\triangleq
\frac{k'(\mathcal I_g)}{\nu_\gamma(\mathcal I_g)}.
\end{equation}
The practical rate is selected as the largest supported rate that does not exceed $\rho_g$, which is formulated as follows:
\begin{equation}
\label{eq:uep4_rate_mapping}
\widetilde r_g
=
\begin{cases}
\max\{r\in\mathcal R_{\mathrm{c}}:r\leq\rho_g\},
&\rho_g\geq r_{\min},\\
r_{\min}, &\rho_g<r_{\min}.
\end{cases}
\end{equation}

Adjacent groups assigned the same nominal rate are then consolidated. The resulting groups are adjusted to satisfy the practical block-size requirement, which is formulated as follows:
\begin{equation}
\label{eq:uep4_final_size_bounds}
T_{\min}\leq|\mathcal I_g|\leq T_{\max},
\  g \in \{1,\ldots,G\}.
\end{equation}
For an oversized equal-rate interval, its initial portion is assigned to the next lower supported rate, while the remaining tokens retain the original rate. If the interval is already at $r_{\min}$, it is split into balanced same-rate blocks. An undersized group is merged with an adjacent lower-rate group when possible. Otherwise, its boundary or rate is adjusted until the minimum block size is satisfied. These operations preserve the importance order and avoid weakening the protection assigned to tokens with smaller drop probabilities.

After the final group boundaries are determined, the payload lengths and protection targets are recomputed.
The supported LDPC code and rate-matching configuration are then selected to obtain the actual coded length $n_g$ and code rate $r_g=k_g/n_g$. Algorithm~\ref{alg:uep4_adaptive_grouping} summarizes the complete grouping procedure.

For fixed system parameters and protection targets, the grouping and
code-rate allocation depend only on the instantaneous SNR $\gamma$. Thus, Algorithm~\ref{alg:uep4_adaptive_grouping}
can be executed offline at representative SNRs, and the resulting group
boundaries and code rates can be stored in a lookup table (LUT) indexed
by a $d$-bit quantization of the instantaneous SNR.
The Tx then retrieves one of the $2^d$ precomputed configurations
through a table lookup, avoiding the online grouping search.

\begin{algorithm}[t]
\caption{Importance-aware UEP for token transmission}
\label{alg:uep4_adaptive_grouping}
\small
\begin{algorithmic}[1]
\raggedright
\Require $T$, $B$, $\{p_i\}_{i=1}^{T}$, $\varepsilon_{\min}$, $\gamma$, $m$,
         $\mathcal R_{\mathrm{c}}$, $T_{\min}$, $T_{\max}$,
         and $B_{\mathrm{crc}}$.
\Ensure Number of groups $G$ and final configurations
        $\{\mathcal I_g,n_g,r_g\}_{g=1}^{G}$.
\State Compute the token targets in \eqref{eq:uep4_token_target}.
\State Initialize provisional groups by consolidating adjacent
       positions with identical $\varepsilon_i$; set $G$ accordingly.
\State Evaluate $\nu_\gamma(\mathcal I_g)$ using
       \eqref{eq:uep4_group_cost} for each initial group.
\While{true}
  \State Form $\mathcal B$ using \eqref{eq:uep4_eligible_boundaries}.
  \If{$\mathcal B=\varnothing$}
    \State \textbf{break}.
  \EndIf
  \State Select $g^\star$ using \eqref{eq:uep4_selected_boundary};
  \State Merge $\mathcal I_{g^\star}$ and
         $\mathcal I_{g^\star+1}$.
  \State Reindex the groups in token order; set $G\gets G-1$.
\EndWhile
\State Compute $\rho_g$ using \eqref{eq:uep4_auxiliary_rate} and
       select $\widetilde r_g$ using \eqref{eq:uep4_rate_mapping}.
\State Consolidate adjacent groups with the same selected rate.
\State Adjust oversized and undersized groups to satisfy
       \eqref{eq:uep4_final_size_bounds}.
\State Reindex the final groups and update $G$.
\State Recompute $k'_g$ and $\varepsilon_g^{\mathrm{tar}}$.
\State Append the CRC and set $k_g=k'_g+B_{\mathrm{crc}}$.
\State Construct the supported channel code for each group to obtain
       $n_g$ and $r_g=k_g/n_g$.
\State \Return $G$, $\{\mathcal I_g,n_g,r_g\}_{g=1}^{G}$.
\end{algorithmic}
\end{algorithm}



\section{Context-Aware AR-Assisted Token Reception with CRC}
\label{sec:context_reception}

Given the transmission configuration determined in
Sec.~\ref{sec:importance_uep}, this section develops context-aware token
inference with the group memberships and channel codes fixed. Each
group $\mathcal I_g$ specifies the token positions processed by its
channel decoder and CRC check. The decoder for group $g$ uses $n_g$
channel LLRs to produce soft outputs for
$k_g=B|\mathcal I_g|+B_{\mathrm{crc}}$ information bits. To exploit token
dependencies, the Rx combines this channel-code information with
AR-based contextual priors. Following the importance order used for
grouping in Sec.~\ref{sec:importance_uep}, the AR model can use token
estimates from more important groups as context for recovering tokens
in subsequent groups.

This combination raises two issues. The AR model assigns probabilities
to complete tokens, whereas LDPC BP processes bit-level information.
Moreover, the estimates reused as context can contain errors and can
already reflect contextual information injected into decoding. After
specifying the AR prior (Sec.~\ref{subsec:ar_context_prior}), we develop
a token-factor interface with extrinsic message exchange to connect the
two representation levels (Sec.~\ref{subsec:extrinsic_token_factor}).
We then use groupwise CRC results to freeze accepted token estimates
and guide further context updates and decoding for unresolved groups,
with the final outcomes determining the reconstruction inputs
(Sec.~\ref{subsec:crc_iterative_reception}).

\subsection{Autoregressive Modeling of Contextual Prior}
\label{subsec:ar_context_prior}
To capture contextual dependencies among the importance-ordered image tokens, we employ an AR model which has the capability of estimating the next token distribution from the preceding tokens in the sequence. Let $p(\mathbf w)$ denote the token distribution induced by applying the tokenizer to the image source. By the probability chain rule, this distribution can be factorized as follows:
\begin{equation}
\label{eq:source_chain_rule}
p(\mathbf w)
=
\prod_{i=1}^{T}p(w_i|\mathbf w_{<i}),
\end{equation}
where $\mathbf w_{<i}=[w_1,\ldots,w_{i-1}]$ denotes the preceding token sequence. We approximate these conditional distributions using an AR model parameterized by ${\boldsymbol \theta}$. Given $\mathbf w_{<i}$, the model outputs a probability distribution over the vocabulary $\mathcal V$, denoted by $p_{\boldsymbol \theta}(\cdot\ |\mathbf w_{<i})$. The resulting sequence model is expressed as follows:
\begin{equation}
\label{eq:ar_sequence_prior}
p(\mathbf w)
\approx
p_{\boldsymbol \theta}(\mathbf w)
=
\prod_{g=1}^{G}\prod_{i\in\mathcal I_g}
p_{\boldsymbol \theta}(w_i|\mathbf w_{<i}).
\end{equation}
The AR model is trained on the reordered sequence $\mathbf w$ defined in \eqref{eq:importance_ordered_profile}, so its conditioning context follows the same order as token grouping and transmission. For $i\in\mathcal I_g$, the conditioning sequence $\mathbf w_{<i}$ spans the preceding groups and the preceding positions within group $g$. Reliable estimates in $\mathbf w_{<i}$ therefore provide context for estimating $w_i$.

To utilize this prior model at the Rx, the true preceding token sequence $\mathbf w_{<i}$ is unavailable and must be replaced by their current estimates. Let $\hat{\mathbf w}_{<i}$ denote the estimated preceding-token sequence for position $i$ at the Rx. The Rx-side contextual prior is defined as follows:
\begin{equation}
\label{eq:receiver_ar_prior}
\pi_i(a)
\triangleq
p_{\boldsymbol \theta}(w_i=a|\hat{\mathbf w}_{<i})
=
\left[
\operatorname{AR}_{\boldsymbol\theta}(\hat{\mathbf w}_{<i})
\right]_a,
\  a\in\mathcal V.
\end{equation}
For $i=1$, the context is empty and the AR model provides the first-token distribution.
The iterative update of this context is described in Sec.~\ref{subsec:crc_iterative_reception}. We next explain how the resulting token-level prior is incorporated into bit-wise LDPC decoding.

\begin{figure}[t]
\centering
\includegraphics[width=0.85\columnwidth]{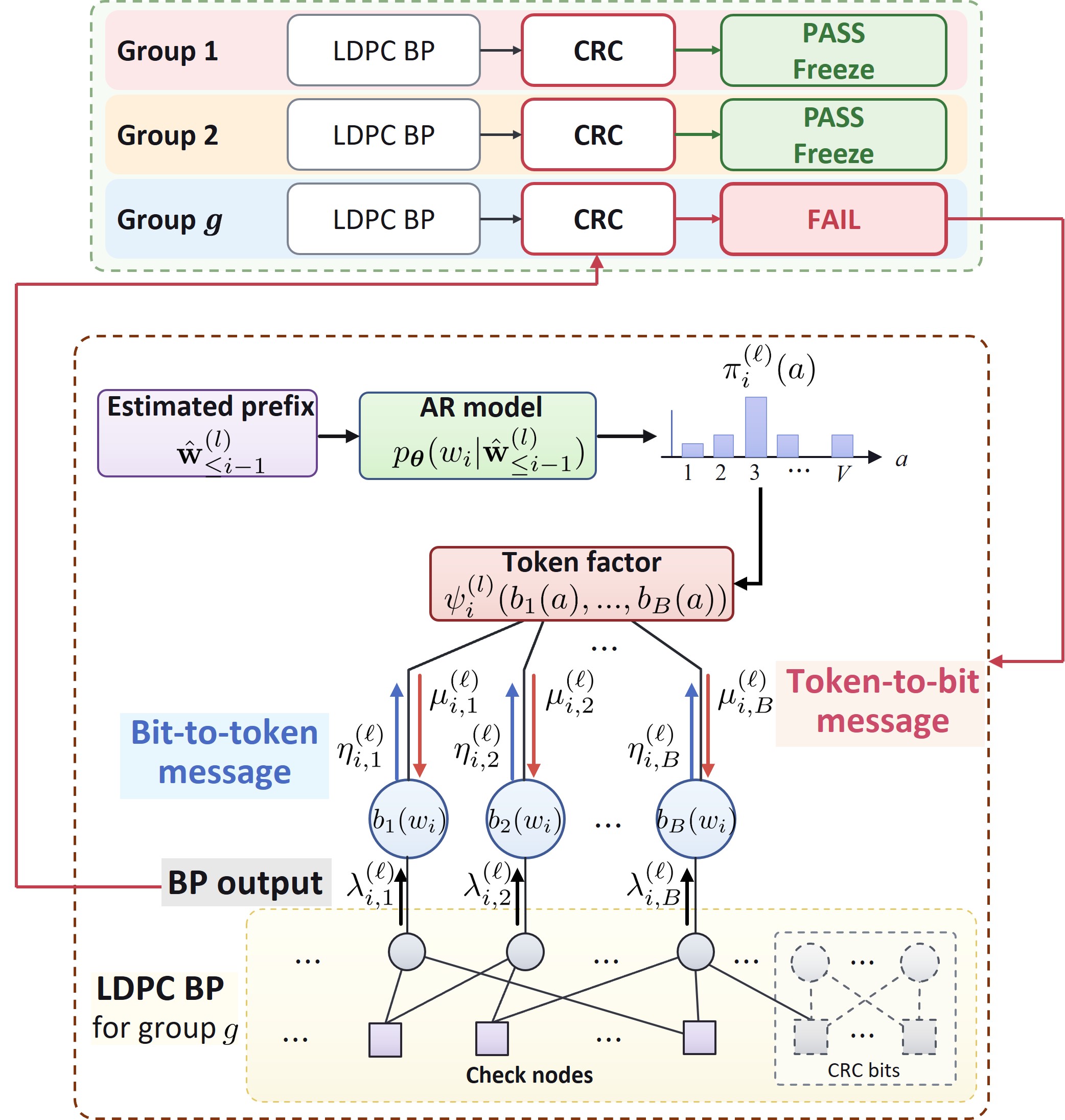}
\caption{Token-factor interface and message exchange with LDPC BP for a token $w_i$ in group $g$.}
\label{Fig: token_factor}
\vspace{-3mm}
\end{figure}

\subsection{Extrinsic Token-Factor Feedback for LDPC Decoding}
\label{subsec:extrinsic_token_factor}
The contextual prior in \eqref{eq:receiver_ar_prior} needs to be incorporated into the decoding process at the Rx. However, it is defined over complete token candidates, whereas LDPC BP operates on bit-wise messages. A straightforward approach is to marginalize the token prior into separate bit-wise probabilities and add the corresponding prior LLRs to the BP decoder. Using these marginals as independent bit priors, however, loses the dependencies among the bits representing the same token.
To preserve these dependencies, we introduce a token factor that connects the token-level prior to bit-wise LDPC decoding.

For each coding group $\mathcal I_g$ selected in Sec.~\ref{sec:importance_uep}, the Rx uses the corresponding channel-code configuration for LDPC decoding. We first specify the groupwise BP update and then construct its contextual input. Let $\ell$ index the information exchanges between the token factors and LDPC BP, rather than the BP iterations within one decoder update.
Let $\boldsymbol\lambda_g^{\mathrm{ch}}=[\lambda_{g,1}^{\mathrm{ch}},\ldots,\lambda_{g,n_g}^{\mathrm{ch}}]^{\mathsf T}$ denote the channel LLR vector for group $g$, obtained from \eqref{eq: bit LLR2}, and let $\mathbf p_g^{(\ell)}\in\mathbb R^{k_g}$ denote the external prior-LLR vector for its information bits. Denoting the BP state retained from the previous exchange by $\mathcal S_g^{(\ell-1)}$, the decoding operation is expressed as
\begin{equation}
\label{eq:stateful_bp_update}
\left(
\boldsymbol\lambda_g^{(\ell)},
\mathcal S_g^{(\ell)}
\right)
=
\operatorname{BP}_g\!\left(
\boldsymbol\lambda_g^{\mathrm{ch}},
\mathbf p_g^{(\ell)},
\mathcal S_g^{(\ell-1)}
\right),
\end{equation}
where $\boldsymbol\lambda_g^{(\ell)}=[\lambda_{g,1}^{(\ell)},\ldots,\lambda_{g,k_g}^{(\ell)}]^{\mathsf T}$ contains the updated LLRs of the information bits, including the payload and CRC bits, and $\mathcal S_g^{(\ell)}$ is the updated BP state. Each decoder update performs $N_{\mathrm{BP}}$ BP iterations while keeping $\mathbf p_g^{(\ell)}$ fixed.

We next construct the groupwise prior vector $\mathbf p_g^{(\ell)}$ from the AR prior and the token-factor messages. At iteration $\ell$, the prior is evaluated from the token sequence obtained at the preceding iteration as follows:
\begin{equation}
\label{eq:iterative_factor_prior}
\pi_i^{(\ell)}(a)
=
p_{\boldsymbol\theta}(
 w_i=a|\hat{\mathbf w}_{<i}^{(\ell-1)}
),
\  a\in\mathcal V.
\end{equation}
Here, $\hat{\mathbf w}^{(\ell-1)}$ contains the token estimates available after the preceding iteration, as described in Sec.~\ref{subsec:crc_iterative_reception}. The corresponding token factor is defined as follows:
\begin{equation}
\label{eq:token_factor_definition}
\psi_i^{(\ell)}\!\left(b_1(a),\ldots,b_B(a)\right)
=
\pi_i^{(\ell)}(a),
\  a\in\mathcal V.
\end{equation}
Unlike independent bit priors, $\psi_i^{(\ell)}$ retains the probability of each complete $B$-bit token representation and therefore the dependencies among its bits. Its values are supplied by $\pi_i^{(\ell)}(a)$, without introducing another learned model.
Fig.~\ref{Fig: token_factor} illustrates the interface between the token factor and LDPC BP, including the bit-wise messages exchanged between them. The token factor is connected to the payload-bit nodes of the corresponding coding group.

We next formulate the messages exchanged between the bit variable nodes and their associated token factors. We refer to messages from a bit node to its token factor as {\em bit-to-token} messages, and those in the reverse direction as {\em token-to-bit} messages.
Since the BP output already contains the token-to-bit message supplied in the preceding iteration, directly feeding it back to the token factor would reuse the same prior information. We therefore form an {\em extrinsic} message by removing the previous token-to-bit contribution.
Let $\lambda_{i,j}^{(\ell-1)}$ denote the current BP a-posteriori LLR for the $j$-th bit of ${\bf b}(w_i)$, and let $\mu_{i,j}^{(\ell-1)}$ denote the token-to-bit message used in the preceding exchange. The bit-to-token extrinsic LLR is calculated as follows:
\begin{equation}
\label{eq:bp_to_token_extrinsic}
\eta_{i,j}^{(\ell)}
\triangleq
\lambda_{i,j}^{(\ell-1)}
-
\mu_{i,j}^{(\ell-1)}.
\end{equation}
For the first exchange, we set $\mu_{i,j}^{(0)}=0$, so that the token factor initially receives the soft information produced by prior-free BP.

To compute the token-to-bit message \(\mu_{i,j}^{(\ell)}\), the token factor combines the AR prior with the extrinsic messages from the other $B-1$ bits. For candidate $a\in\mathcal V$, the corresponding log-domain score excluding the destination bit $b_j(w_i)$ is formulated as follows:
\begin{equation}
\label{eq:token_factor_extrinsic_score}
\Phi_{i,j}^{(\ell)}(a)
\triangleq
\log \pi_i^{(\ell)}(a)
+
\sum_{q\neq j} b_q(a)\eta_{i,q}^{(\ell)}.
\end{equation}
The resulting token-to-bit LLR is then calculated as follows:
\begin{equation}
\label{eq:token_factor_to_bit_message}
\mu_{i,j}^{(\ell)}
=
\log
\frac{
\displaystyle
\sum_{a\in\mathcal V:\,b_j(a)=1}
\exp\!\left(\Phi_{i,j}^{(\ell)}(a)\right)
}{
\displaystyle
\sum_{a\in\mathcal V:\,b_j(a)=0}
\exp\!\left(\Phi_{i,j}^{(\ell)}(a)\right)
}.
\end{equation}
Excluding $\eta_{i,j}^{(\ell)}$ from \eqref{eq:token_factor_extrinsic_score} prevents the message of bit $j$ from being returned to the same bit through the token factor.

For coding group $g$, let $\mathbf m_g^{(\ell)}$ collect the messages in \eqref{eq:token_factor_to_bit_message} for all payload bits of the token positions in $\mathcal I_g$. Since the AR model describes image tokens but not the CRC field, no contextual prior is assigned to the CRC bits. The external prior supplied to the information-bit variable nodes is therefore constructed as follows:
\begin{equation}
\label{eq:group_context_prior}
\mathbf p_g^{(\ell)}
=
\big[
(\mathbf m_g^{(\ell)})^{\mathsf T},
\mathbf 0_{B_{\mathrm{crc}}}^{\mathsf T}
\big]^{\mathsf T}.
\end{equation}
The resulting $\mathbf p_g^{(\ell)}$ is then supplied to the groupwise BP update in \eqref{eq:stateful_bp_update}, which produces the updated information-bit LLRs $\boldsymbol\lambda_g^{(\ell)}$.

Let $\check{\mathbf u}_g^{(\ell)}=[\check u_{g,1}^{(\ell)},\ldots,\check u_{g,k_g}^{(\ell)}]^{\mathsf T}$ denote the hard decisions on these information bits. Since a positive LLR favors bit value one, the decisions are calculated as 
\begin{equation}
\label{eq:bp_hard_information_bits}
\check u_{g,q}^{(\ell)}
=
\mathbf 1\!\left\{\lambda_{g,q}^{(\ell)}>0\right\},
\  q\in \{1,\ldots,k_g\},
\end{equation}
where $\mathbf 1\{\cdot\}$ denotes the indicator function. The payload bits are then mapped back to hard-token decisions as follows:
\begin{equation}
\label{eq:bp_hard_token_decision}
\check w_i^{(\ell)}
=
\mathbf b^{-1}\!\left(
 \left[\mathbf 1\!\left\{\lambda_{i,j}^{(\ell)}>0\right\}\right]_{j=1}^{B}
\right),
\  i\in\mathcal I_g,
\end{equation}
where $\mathbf b^{-1}$ maps each $B$-bit binary vector back to its corresponding token index introduced in Sec.~\ref{subsec:wireless_system}. These decisions are accepted only if the decoded information block passes the CRC check.

Let $\operatorname{CRCcheck}(\check{\mathbf u}_g^{(\ell)})$ return one if the CRC recomputed from the first $B|\mathcal I_g|$ decoded payload bits matches the final $B_{\mathrm{crc}}$ decoded bits, and zero otherwise. We denote the CRC-pass indicator of group $g$ after iteration $\ell$ by $\chi_g^{(\ell)}$. With $\chi_g^{(0)}=0$ before the first prior-assisted CRC check, the indicator is updated as follows:
\begin{equation}
\label{eq:crc_pass_indicator}
\chi_g^{(\ell)}
=
\begin{cases}
1,
&\chi_g^{(\ell-1)}=1,\\[2pt]
\operatorname{CRCcheck}(\check{\mathbf u}_g^{(\ell)}),
&\chi_g^{(\ell-1)}=0.
\end{cases}
\end{equation}
Thus, $\chi_g^{(\ell)}=1$ records a CRC pass at the current or an earlier iteration; a previously CRC-passed group is not decoded or checked again. If $\chi_g^{(\ell)}=0$, the BP output remains available to form $\eta_{i,j}^{(\ell+1)}$ in \eqref{eq:bp_to_token_extrinsic} for the next exchange.

\subsection{Iterative Token Refinement with CRC}
\label{subsec:crc_iterative_reception}
If a coding group passes the CRC check, its BP-decoded tokens are accepted and further decoding of that group is stopped. Otherwise, the token sequence used for context is updated to obtain a new prior for the next decoding attempt. Since the AR model takes hard tokens as input, this update requires hard-token estimates. However, estimates obtained directly from the latest BP output $\boldsymbol\lambda_g^{(\ell)}$ already reflect the contextual prior supplied through the token-to-bit messages. Reusing these estimates as AR input can therefore feed prior-influenced decisions back into subsequent prior estimation. We instead construct the context tokens by combining the current contextual prior with the fixed score $S_i^{(0)}(a)$ in \eqref{eq:prior_free_token_score}.
It prevents previously injected prior information from being reused in subsequent context updates.
This rationale is also experimentally validated in Sec.~\ref{subsec:simulation_context_ablation}.

At iteration $\ell$, the AR model uses this common sequence to calculate $\pi_i^{(\ell)}(a)$ in \eqref{eq:iterative_factor_prior}. Only groups with $\chi_g^{(\ell-1)}=0$ receive new token-to-bit messages and undergo BP decoding. Their hard decisions and CRC indicators are then obtained from \eqref{eq:bp_hard_information_bits}--\eqref{eq:crc_pass_indicator}.
The CRC indicators determine the token sequence used in the next iteration. Previously CRC-passed groups retain their tokens, newly CRC-passed groups use the BP hard decisions defined in \eqref{eq:bp_hard_token_decision}, and CRC-failed groups use prior-free token score combined with the current prior to update $\mathbf{\hat w}^{(\ell)}$. For $i\in\mathcal I_g$, the update is formulated as follows:
\begin{equation}
\label{eq:parallel_context_update}
\hat w_i^{(\ell)}
\!=\!
\begin{cases}
\hat w_i^{(\ell-1)},
&\text{if }\chi_g^{(\ell-1)}=1,\\[3pt]
\check w_i^{(\ell)},
&\text{else if }\chi_g^{(\ell)}=1,\\[4pt]
\displaystyle\underset{a\in\mathcal V}{\text{argmax}}
\big\{S_i^{(0)}(a)+\log\pi_i^{(\ell)}(a)\big\},
&\text{else if }\chi_g^{(\ell)}=0.
\end{cases}
\end{equation}
The first case freezes an accepted sequence without further BP or token detection. The second case accepts the current BP hard decision. The third case supplies a provisional context estimate, not a CRC-passed decoding result.

The procedure stops when all indicators equal one or when the maximum number of iterations $L_{\max}$ is reached. A CRC-passed group's indicator and token estimates remain unchanged for all remaining iteration indices. Thus, even when decoding stops early, $\chi_g^{(L_{\max})}$ and $\hat{\mathbf w}^{(L_{\max})}$ denote the retained final results; no further decoding is performed merely to reach this index.

Using the final CRC indicators, the first CRC-failed group is defined as follows:
\begin{equation}
\label{eq:first_failed_group}
\begin{aligned}
g_{\mathrm f}
\!=\!\min\big(&\{g\in\{1,\ldots,G\}:\chi_g^{(L_{\max})}\!=\!0\}
\cup\{G+1\}\big).
\end{aligned}
\end{equation}
If $g_{\mathrm f}=G+1$, it means that every group is CRC-passed. Otherwise, $g_{\mathrm f}$ identifies the first failed group. To support reconstruction after an unresolved group, we assume that the detokenizer interface $\mathcal D$ can reconstruct from a leading subsequence of the importance-ordered token sequence while applying its importance-order demapping. For $g_{\mathrm f}>1$, the receiver retains the CRC-passed prefix and drops all tokens from group $g_{\mathrm f}$ onward. The detokenizer input is formulated as follows:
\begin{equation}
\label{eq:crc_suffix_drop}
\hat{\mathbf w}_{\mathrm{dec}}
=
\hat{\mathbf w}_{\leq t_{g_{\mathrm f}-1}}^{(L_{\max})},
\  1<g_{\mathrm f}\leq G+1.
\end{equation}
If $g_{\mathrm f}=G+1$, the complete sequence is retained.
If $g_{\mathrm f}=1$, the first group remains CRC-failed and dropping the entire sequence would leave no input for reconstruction. In this case, only its final token-detection result is retained, and all subsequent groups are dropped.
Therefore, the decoder input is formulated as follows:
\begin{equation}
\label{eq:first_group_fallback}
\hat{\mathbf w}_{\mathrm{dec}}
=
\hat{\mathbf w}_{\mathcal I_1}^{(L_{\max})},
\  g_{\mathrm f}=1.
\end{equation}
The image is then reconstructed as $\hat{\mathbf x}=\mathcal D(\hat{\mathbf w}_{\mathrm{dec}})$.
The proposed context-aware AR-assisted token reception with CRC is summarized in Algorithm~\ref{alg:crc_aided_token_reception}.

\begin{algorithm}[t]
\caption{Context-aware AR-assisted token reception}
\label{alg:crc_aided_token_reception}
\small
\begin{algorithmic}[1]
\raggedright
\Require Channel LLRs $\{\boldsymbol\lambda_g^{\mathrm{ch}}\}_{g=1}^{G}$,
         group and channel-code configurations selected by
         Algorithm~\ref{alg:uep4_adaptive_grouping}.
\Ensure Image-decoder input $\hat{\mathbf w}_{\mathrm{dec}}$.
\State Run prior-free decoding and retain each coded group's BP state.
\State Compute $S_i^{(0)}(a)$ using \eqref{eq:prior_free_token_score}
       and initialize $\hat{\mathbf w}^{(0)}$ using
       \eqref{eq:prior_free_token_decision}.
\State Set $\chi_g^{(0)}=0$ for all groups and $\mu_{i,j}^{(0)}=0$.
\For{$\ell=1,\ldots,L_{\max}$}
  \State Evaluate the AR model on $\hat{\mathbf w}^{(\ell-1)}$
         to get $\pi_i^{(\ell)}$ using \eqref{eq:iterative_factor_prior}.
  \State For groups with $\chi_g^{(\ell-1)}=0$, compute the
         bit-to-token and token-to-bit messages using
         \eqref{eq:bp_to_token_extrinsic} and
         \eqref{eq:token_factor_to_bit_message}.
  \State Update these groups by \eqref{eq:stateful_bp_update} with
         $N_{\mathrm{BP}}$ BP iterations and fixed priors.
  \State Obtain hard information bits and tokens using
         \eqref{eq:bp_hard_information_bits} and
         \eqref{eq:bp_hard_token_decision}.
  \State Update $\chi_g^{(\ell)}$ for every group using
         \eqref{eq:crc_pass_indicator}.
  \State Form $\hat{\mathbf w}^{(\ell)}$ using
         \eqref{eq:parallel_context_update}; keep previously passed
         groups fixed and freeze newly passed groups.
  \If{$\chi_g^{(\ell)}=1$ for every $g$}
    \State Retain the current indicators and token estimates unchanged
           through index $L_{\max}$, without further decoding.
    \State \textbf{break}.
  \EndIf
\EndFor
\State Determine $g_{\mathrm f}$ from $\{\chi_g^{(L_{\max})}\}_{g=1}^{G}$
       using \eqref{eq:first_failed_group}.
\If{$g_{\mathrm f}=1$}
  \State Retain only the first group's token estimates using
         \eqref{eq:first_group_fallback}; drop groups $2,\ldots,G$.
\Else
  \State Use \eqref{eq:crc_suffix_drop}; retain all tokens when
         $g_{\mathrm f}=G+1$, or drop groups $g_{\mathrm f},\ldots,G$ otherwise.
\EndIf
\State \Return $\hat{\mathbf w}_{\mathrm{dec}}$.
\end{algorithmic}
\end{algorithm}
\begin{table*}[t]
\centering
\caption{Comparison of transmission overhead, reconstruction quality,
and token error rate over Rayleigh fading channels.}
\vspace{-2mm}
\label{tab:comparison}

\begingroup
\renewcommand{\arraystretch}{1.10}
\setlength{\tabcolsep}{4.0pt}
\setlength{\arrayrulewidth}{0.4pt}

\resizebox{0.8\textwidth}{!}{%
\begin{tabular}{
|l|c||
r|c@{\hspace{8pt}}c|
r|c@{\hspace{8pt}}c|
r|c@{\hspace{8pt}}c|
r|c@{\hspace{8pt}}c|
}
\hline

\multirow{2}{*}{Scheme}
& \multirow{2}{*}{Rate setting}
& \multicolumn{3}{c|}{SNR = 2 dB}
& \multicolumn{3}{c|}{SNR = 4 dB}
& \multicolumn{3}{c|}{SNR = 6 dB}
& \multicolumn{3}{c|}{SNR = 8 dB} \\
\cline{3-14}
& & Bits & rFID & TER
  & Bits & rFID & TER
  & Bits & rFID & TER
  & Bits & rFID & TER \\
\hline


EEP-BP\cite{LDPC} & $1/3$
& 9216 & 36.89 & 0.3370
& 9216 & 24.77 & 0.2337
& 9216 & 16.67 & 0.1530
& 9216 & 12.19 & 0.0997 \\

EEP-PD\cite{ContextTokComm, LLM-SC} & $1/3$
& 9216 & 22.15 & 0.2857
& 9216 & 15.30 & 0.1979
& 9216 & 10.95 & 0.1280
& 9216 & 8.83 & 0.0845 \\

FUEP-PD\cite{TokComm_UEP,ContextTokComm, LLM-SC} & $1/4,1/3,1/2$
& 9228 & 17.28 & 0.2687
& 9228 & 12.01 & 0.1831
& 9228 & 9.12 & 0.1201
& 9228 & 7.80 & 0.0782 \\

EEP-NSR\cite{R-DeepSC} & $1/3$
& 9216 & 24.30 & 0.2887
& 9216 & 16.12 & 0.1940
& 9216 & 11.50 & 0.1273
& 9216 & 9.12 & 0.0836 \\

FUEP-NSR\cite{TokComm_UEP,R-DeepSC} & $1/4,1/3,1/2$
& 9228 & 18.63 & 0.2741
& 9228 & 12.69 & 0.1851
& 9228 & 9.63 & 0.1220
& 9228 & 7.98 & 0.0796 \\

\hline

DeepJSCC\cite{DeepJSCC} & $1/3$
& 9216 & 17.19 & 0.2435
& 9216 & 11.86 & 0.1676
& 9216 & 8.94 & 0.1122
& 9216 & 7.58 & 0.0738 \\

\hline

\textbf{Proposed} & $|\mathcal{R}|=8$
& \textbf{8490} & \textbf{10.67} & \textbf{0.1745}
& \textbf{7100} & \textbf{8.41} & \textbf{0.1155}
& \textbf{6003} & \textbf{7.26} & \textbf{0.0735}
& \textbf{5276} & \textbf{6.77} & \textbf{0.0480} \\


\hline
\noalign{\vskip 3pt}
\hline

EEP-BP\cite{LDPC} & $1/2$
& 6144 & 60.84 & 0.4951
& 6144 & 40.75 & 0.3960
& 6144 & 26.78 & 0.2440
& 6144 & 18.12 & 0.1633 \\

EEP-PD\cite{ContextTokComm, LLM-SC} & $1/2$
& 6144 & 36.84 & 0.4218
& 6144 & 25.15 & 0.3064
& 6144 & 16.82 & 0.2078
& 6144 & 12.02 & 0.1389 \\

FUEP-PD\cite{TokComm_UEP,ContextTokComm, LLM-SC} & $2/5,1/2,2/3$
& 6150 & 28.99 & 0.3947
& 6150 & 19.28 & 0.2809
& 6150 & 13.54 & 0.1880
& 6150 & 9.95 & 0.1259 \\

EEP-NSR\cite{R-DeepSC} & $1/2$
& 6144 & 40.66 & 0.4311
& 6144 & 27.12 & 0.3067
& 6144 & 17.80 & 0.2078
& 6144 & 12.46 & 0.1369 \\

FUEP-NSR\cite{TokComm_UEP,R-DeepSC} & $2/5,1/2,2/3$
& 6150 & 31.92 & 0.4031
& 6150 & 20.84 & 0.2852
& 6150 & 14.01 & 0.1930
& 6150 & 10.28 & 0.1273 \\

\hline

DeepJSCC\cite{DeepJSCC} & $1/2$
& 6144 & 29.00 & 0.3727
& 6144 & 19.04 & 0.2721
& 6144 & 12.92 & 0.1905
& 6144 & 9.47 & 0.1294 \\

\hline

\textbf{Proposed} & $|\mathcal{R}|=6$
& \textbf{6814} & \textbf{18.05} & \textbf{0.2795}
& \textbf{5978} & \textbf{12.32} & \textbf{0.1884}
& \textbf{5290} & \textbf{9.29} & \textbf{0.1241}
& \textbf{4795} & \textbf{7.81} & \textbf{0.0825} \\

\hline
\end{tabular}%
}
\endgroup
\vspace{-2mm}
\end{table*}

\section{Simulation Results}
\label{sec:simulation_results}

In this section, we evaluate the proposed IC-TokComm framework in terms of reconstruction
quality, token recovery, communication overhead, and processing complexity.
We use 5,000 images from the ImageNet-1k validation set~\cite{ImageNet},
resized and center-cropped to $256\times256$ pixels. The pretrained
One-D-Piece-S-256 tokenizer~\cite{onedpiece} represents each image using
$T=256$ tokens with $B=12$ bits per token.
We use the marginal drop profile $p_i=(i-1)/T$ and set $\varepsilon_{\min}=1/T$.
Consequently, \eqref{eq:uep4_token_target} reduces to $\varepsilon_i=\max\{1,i-1\}/T$ in all experiments.
The contextual-prior model is a GPT-2-style light AR predictor~\cite{GPT2}, trained on the same importance-ordered sequences from 100,000 ImageNet-1k training images using erroneous token
contexts generated over an uncoded 4-QAM Rayleigh fading channel at an average
SNR of 5~dB.

During evaluation, we consider 4-QAM over an image-level Rayleigh
block-fading channel and employ 5G NR LDPC codes for the digital baselines.
For adaptive grouping, $(T_{\min},T_{\max})=(12,128)$. The supported rate
sets are
$\mathcal R=\{1/5,1/4,1/3,1/2,2/3,3/4,4/5,1\}$ for $|\mathcal R|=8$
and
$\mathcal R=\{1/3,1/2,2/3,3/4,4/5,1\}$ for $|\mathcal R|=6$.
The LUT in Sec.~\ref{subsec:uep4_merging} quantizes the instantaneous SNR
range from $-12$ to $20$~dB into $2^{12}$ intervals. Each BP update uses
$N_{\mathrm{BP}}=20$ iterations, and IC-TokComm performs at most
$L_{\max}=3$ information exchanges.
Reconstruction quality is measured by rFID~\cite{FID}, and TER~\cite{ToDMA,ContextTokComm} is evaluated
over the full detected token sequence before suffix dropping. Communication
overhead is the average number of transmitted coded bits per image, including
CRC bits when present.

\subsection{Performance Comparison with Other Baselines}
\label{subsec:simulation_comparison}

Table~\ref{tab:comparison} compares the proposed IC-TokComm
framework with six primary baselines. The LDPC-based baselines
combine equal or fixed unequal protection with conventional BP
decoding, prior-aided detection, or neural sequence refinement.

\emph{EEP} encodes the complete token
payload in a single LDPC block~\cite{LDPC} ($G=1$).
Motivated by importance-dependent token protection
in~\cite{TokComm_UEP}, we construct a \emph{fixed UEP (FUEP)}
baseline that partitions the importance-ordered token sequence
into three nearly equal-sized groups of consecutive tokens ($G=3$).
Prescribed unequal LDPC code rates provide stronger protection
to groups of more important tokens. The group boundaries and
code rates remain fixed across channel realizations.

\emph{Prior-aided detection (PD)} adapts the Rx-side
principle of combining channel likelihood with contextual priors
in~\cite{ContextTokComm, LLM-SC} to LDPC-decoded image tokens using the
AR model described above.
Specifically, PD first obtains the prior-free token estimates
$\hat{\mathbf w}^{(0)}$ using
\eqref{eq:prior_free_token_decision}. The AR model is then
evaluated on this sequence, and the token decisions are given by
\begin{align}
\label{eq: PD}
\hat w_i^{\mathrm{PD}}
=
\operatorname*{argmax}_{a\in\mathcal V}
\left\{
S_i^{(0)}(a)
+
\log p_\theta
\bigl(
w_i=a
\mid
\hat{\mathbf w}_{<i}^{(0)}
\bigr)
\right\}.
\end{align}
This applies the last decision metric in
\eqref{eq:parallel_context_update} once after the initial BP
decoding, without token-factor feedback, CRC-dependent
updates, or further BP decoding.

Learned semantic correction has been investigated for robust
text transmission in~\cite{R-DeepSC}. To evaluate neural
correction after channel decoding in the present setting, we
implement \emph{neural sequence refinement (NSR)} using a
bidirectional Transformer that refines the complete
BP-decoded token sequence in one forward pass.
The NSR model is trained on ImageNet-1k training token
sequences, with erroneous token inputs generated by uncoded
4-QAM transmission over a Rayleigh block-fading channel at an
average SNR of 5~dB.

Following the end-to-end JSCC approach in~\cite{DeepJSCC},
we implement a token-domain \emph{DeepJSCC} baseline using
a Transformer-based encoder and decoder trained end-to-end
for token recovery over an uncoded 4-QAM Rayleigh
block-fading channel at an average SNR of 5~dB.
For each transmission budget, the encoder maps the $T$-token
input to a latent representation whose dimension is set equal
to the corresponding transmitted-bit budget, and applies
one-bit scalar quantization to its components.
At the Rx, soft latent estimates derived from the received
signal are supplied to the neural decoder, which recovers the
complete token sequence.
Details on model complexities are provided in
Table~\ref{tab:computational_complexity} in Sec.~\ref{subsec:simulation_complexity}.

Based on these transmission and reception operations, the six
primary baselines are defined as follows:
\begin{itemize}[leftmargin=*,itemsep=1pt,topsep=2pt]

\item \emph{EEP-BP}\cite{LDPC}:
Single-block EEP with conventional BP decoding.

\item \emph{EEP-PD}\cite{ContextTokComm, LLM-SC}:
Single-block EEP with BP decoding followed by PD
in~\eqref{eq: PD}.

\item \emph{FUEP-PD}\cite{TokComm_UEP,ContextTokComm, LLM-SC}:
Fixed three-group UEP with BP decoding followed by the same PD.

\item \emph{EEP-NSR}\cite{R-DeepSC}:
Single-block EEP with BP decoding followed by NSR.

\item \emph{FUEP-NSR}\cite{TokComm_UEP,R-DeepSC}:
Fixed three-group UEP with BP decoding followed by NSR.

\item \emph{DeepJSCC}\cite{DeepJSCC}:
Token-domain neural JSCC with transmission budgets matched
to the corresponding EEP configurations.

\end{itemize}
All LDPC-based baselines use $B_{\mathrm{crc}}=0$, whereas
DeepJSCC employs neither separate channel coding nor CRC.
All six baselines reconstruct from their complete recovered
token sequences. IC-TokComm  instead uses adaptive
grouping, token-factor feedback, CRC-guided iterative refinement,
and prefix reconstruction, with $B_{\mathrm{crc}}=16$ bits per
group. For the fixed digital configurations, we use
$r\in\{1/3,1/2\}$ for EEP and
$(r_1,r_2,r_3)=(1/4,1/3,1/2)$ or
$(2/5,1/2,2/3)$ for FUEP.

Table~\ref{tab:comparison} reports transmitted bits, rFID, and TER for the
two transmission-budget configurations. For reference, the rFID obtained with perfectly
recovered tokens and no token dropping is {\bf 6.67}, representing
the reconstruction quality achievable without errors. The proposed IC-TokComm framework achieves
lower rFID and TER than the fixed-transmission baselines and generally offers
a better reconstruction-overhead tradeoff.

\begin{figure}[t]
    \centering

    \includegraphics[width=\columnwidth]
    {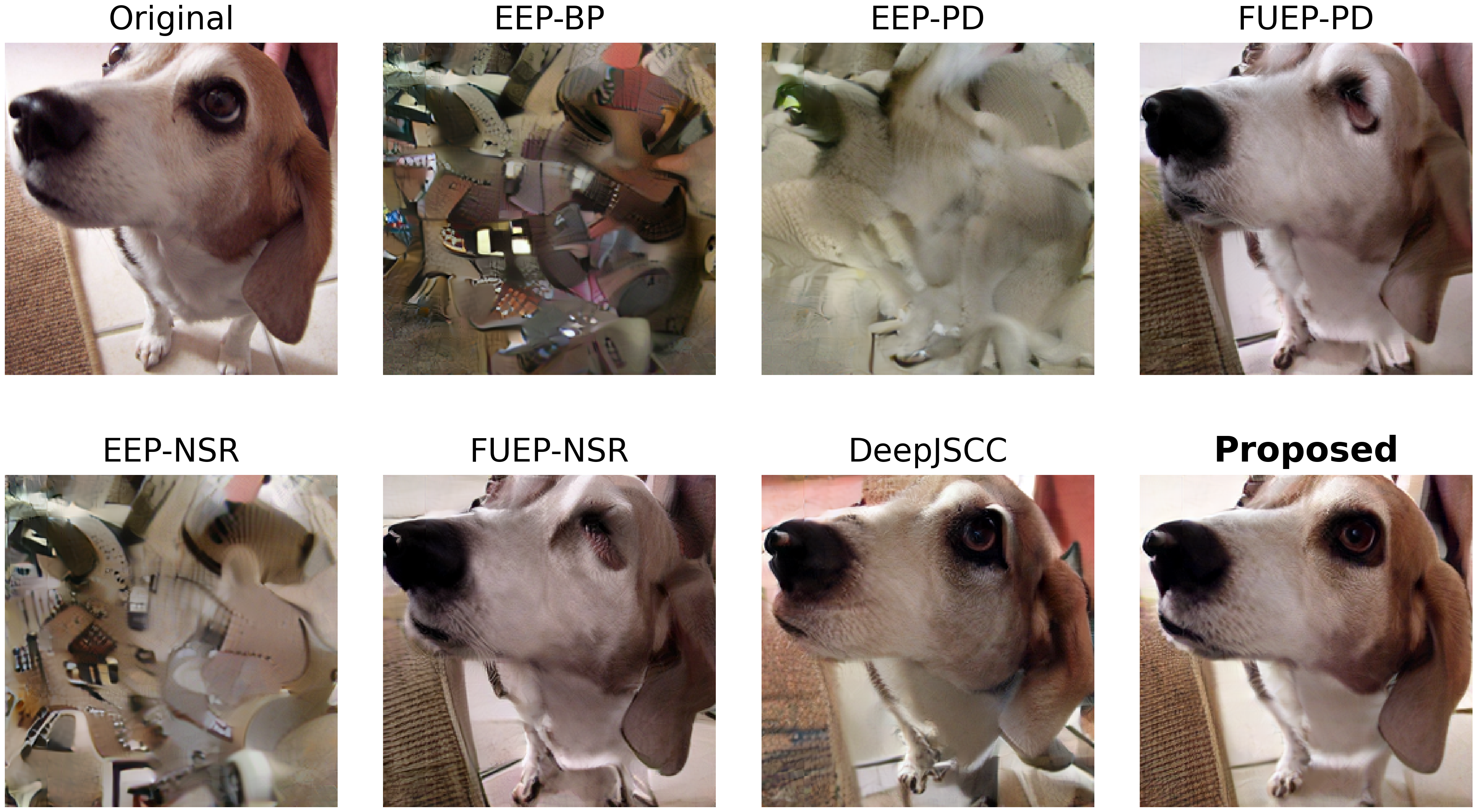}%

    \caption{Visual comparison of reconstructed images at an instantaneous SNR of $-2$~dB. EEP-BP, EEP-PD, and EEP-NSR use $r=1/3$, whereas FUEP-PD and FUEP-NSR use $(r_1,r_2,r_3)=(1/4,1/3,1/2)$. DeepJSCC is configured to have the same transmission overhead as the EEP schemes. The proposed IC-TokComm framework uses adaptive grouping and rate allocation with $|\mathcal R|=8$.}
    \label{fig:visual_comparison}
    \vspace{-3mm}
\end{figure}

Comparing EEP-BP with EEP-PD demonstrates the benefit of exploiting
contextual information without changing the transmission configuration.
FUEP-PD further improves the tradeoff by assigning differentiated protection according to the ordered drop-probability profile. EEP-NSR and FUEP-NSR also improve token
recovery over conventional BP by implicitly exploiting inter-token
correlations, whereas PD explicitly combines the contextual prior with the
prior-free token score. Their comparison therefore distinguishes two uses of
learned token dependencies at the Rx: prior-aided detection
and post-decoding sequence refinement.
DeepJSCC provides an end-to-end token-recovery reference. Unlike the other baselines, it learns a direct
mapping between the token sequence and a quantized channel representation,
without explicit UEP, channel coding, or a separate contextual-prior model.
This comparison examines whether the explicit use of token importance and
context in IC-TokComm provides an advantage over a jointly
trained token-domain transmission link.
Fig.~\ref{fig:visual_comparison} presents a visual comparison under a common
channel realization. Relative to the displayed baselines, IC-TokComm
 better preserves the main image structures,
consistent with the quantitative results in Table~\ref{tab:comparison}.

\subsection{Ablation of Token Grouping and Reception}
\label{subsec:simulation_grouping_ablation}

The two additional comparison schemes are used as Tx- and Rx-side ablations:
\begin{itemize}[leftmargin=*,itemsep=1pt,topsep=2pt]
\item \emph{RUEP-PD:} Fixed three-group UEP with rates adapted to the
instantaneous SNR using the coded-length model and position-dependent
protection targets, followed by PD.
\item \emph{GUEP-PD:} Adaptive token grouping and code-rate allocation using
Sec.~\ref{subsec:uep4_merging}, followed by the same PD receiver.
\end{itemize}
Both schemes use $B_{\mathrm{crc}}=0$, no token-factor feedback or iterative
refinement, and reconstruct from all detected tokens. Table~\ref{tab:scheme_components} summarizes the Tx and Rx
configurations of the LDPC-based comparison schemes.

\begin{table}[t]
\centering
\caption{Configurations of the comparison schemes.}
\label{tab:scheme_components}
\begingroup
\scriptsize
\setlength{\tabcolsep}{3.2pt}
\renewcommand{\arraystretch}{1.08}
\begin{tabular}{|l||c|c|c|}
\hline
\textbf{Scheme}
& \makecell[c]{Token\\grouping}
& \makecell[c]{Code-rate\\allocation}
& \makecell[c]{Rx\\processing} \\
\hline
EEP-BP   & $G=1$           & Fixed    & BP  \\
\hline
EEP-PD   & $G=1$           & Fixed    & PD  \\
FUEP-PD  & Fixed, $G=3$    & Fixed    & PD  \\
EEP-NSR  & $G=1$           & Fixed    & NSR \\
FUEP-NSR & Fixed, $G=3$    & Fixed    & NSR \\
\hline
RUEP-PD  & Fixed, $G=3$    & Adaptive & PD  \\
GUEP-PD  & Adaptive        & Adaptive & PD  \\
\hline
\end{tabular}
\endgroup
\vspace{-3mm}
\end{table}

\begin{figure*}[t]
    \centering
    \vspace{-3mm}
    \includegraphics[width=1.8\columnwidth]
    {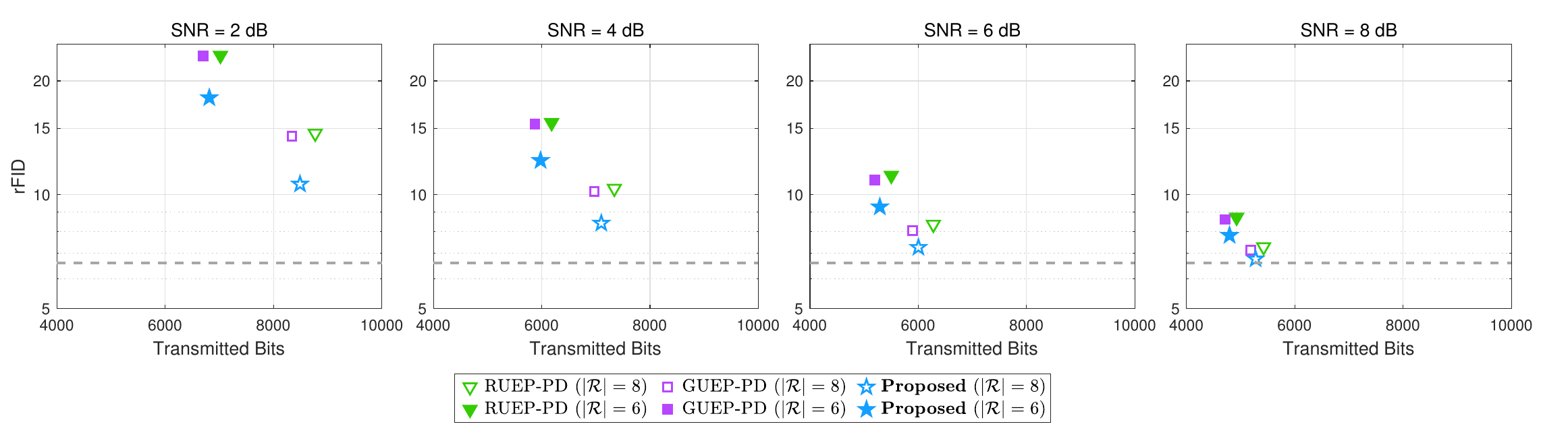}%
    \vspace{-3mm}
    \caption{Ablation study of Tx adaptation and Rx processing based on the
    rFID--transmitted-bit overhead tradeoff.}
    \label{fig:grouping_ablation}
    \vspace{-3mm}
\end{figure*}

Fig.~\ref{fig:grouping_ablation} compares RUEP-PD, GUEP-PD, and the
proposed IC-TokComm framework for both candidate rate sets. Because RUEP-PD and GUEP-PD
use the same prior-aided detector, their comparison isolates the effect of
adaptive token grouping beyond rate allocation over fixed groups.
Unlike fixed-group rate allocation, adaptive grouping balances longer-block coding gains against the extra
redundancy imposed on tokens with larger drop probabilities by stricter group targets. In the reported operating points, GUEP-PD generally
attains comparable or lower rFID with fewer transmitted bits than RUEP-PD.

Comparing GUEP-PD with IC-TokComm evaluates the additional
benefit of the proposed receiver processing. IC-TokComm  further
improves reconstruction by incorporating contextual priors into BP and using
CRC outcomes for iterative refinement and prefix reconstruction. Because the
reported overhead includes the CRC bits, this comparison accounts for the
additional transmission cost of CRC-aided reception. The comparison captures
the combined effect of token-factor feedback, CRC-guided iteration, and
suffix dropping rather than isolating each receiver component individually.

\subsection{Effect of the Context-Update Rule}
\label{subsec:simulation_context_ablation}

\emph{BP-Context} is an additional Rx-side ablation that directly
maps the latest BP posterior LLRs $\boldsymbol\lambda_g^{(\ell)}$ to hard tokens and uses them as the next
AR input. Table~\ref{tab:context_update_comparison} compares this variant with IC-TokComm for $|\mathcal R|=8$. Both use the same transmission configuration, token-factor interface, iteration limits, and CRC-based
stopping and suffix-dropping rules; they differ only in how the provisional context is updated for CRC-failed groups. IC-TokComm  applies the last criterion in \eqref{eq:parallel_context_update}, combining the fixed prior-free token score $S_i^{(0)}(a)$ with the current contextual prior. CRC-passed groups retain
their accepted BP-decoded tokens in both receivers.

The proposed IC-TokComm framework consistently achieves lower rFID than BP-Context. Since the latest BP posterior $\boldsymbol\lambda_g^{(\ell)}$ already incorporates the injected contextual information, directly feeding its hard decisions back to the AR model may reinforce prior-influenced errors in subsequent iterations. These results support the context-update strategy in \eqref{eq:parallel_context_update}, which avoids directly reusing $\boldsymbol\lambda_g^{(\ell)}$ to construct the next AR model input.

\begin{table}[t]
\centering
\scriptsize
\caption{Comparison of rFID between BP-Context and the proposed IC-TokComm framework with
$|\mathcal R|=8$.}
\label{tab:context_update_comparison}
\setlength{\tabcolsep}{5.5pt}
\begin{tabular}{|c|c||c|c|}
\hline
\multirow{2}{*}{\shortstack{SNR\\(dB)}} &
\multirow{2}{*}{\shortstack{Transmitted\\bits}} &
\multicolumn{2}{c|}{rFID} \\
\cline{3-4}
& & BP-Context & \textbf{Proposed} \\
\hline
2 & 8490 & 14.25 & \textbf{10.67} \\
4 & 7100 & 10.39 & \textbf{8.41} \\
6 & 6003 & 8.29  & \textbf{7.26} \\
8 & 5276 & 7.26  & \textbf{6.77} \\
\hline
\end{tabular}
\vspace{-5mm}
\end{table}

\subsection{Computational Complexity}
\label{subsec:simulation_complexity}
Table~\ref{tab:computational_complexity} summarizes model size,
computation, and component-wise latency, averaged over SNRs of 2, 4, 6, and
8~dB. The experiments use an Intel Core i7-13700KF CPU and an NVIDIA
GeForce RTX 3060 Ti GPU. The proposed IC-TokComm framework uses $|\mathcal R|=8$, while
EEP and FUEP use the corresponding high-bit configurations. The
\emph{token-domain model} denotes the additional neural modules operating
between the image tokenizer and detokenizer. The common image tokenizer and
detokenizer are reported separately. Model complexity is evaluated in terms of parameter counts and floating-point operations (FLOPs), while latency is measured for individual processing
components. Note that the measured latency may vary depending
on the hardware, software realization, and degree of parallelization.

\begin{table*}[t]
\centering
\caption{Complexity comparison of the considered schemes, averaged over
SNRs of 2, 4, 6, and 8~dB.}
\label{tab:computational_complexity}
\vspace{-2mm}
\begingroup
\scriptsize
\renewcommand{\arraystretch}{1.10}
\setlength{\tabcolsep}{3.2pt}

\begin{adjustbox}{max width=0.95\textwidth}
\begin{tabular}{|c|ccc|c||ccc|c||ccccc|c|}
\hline
\multirow{2}{*}{Scheme}
& \multicolumn{4}{c||}{Parameters (M)}
& \multicolumn{4}{c||}{FLOPs (G)}
& \multicolumn{6}{c|}{Latency (ms)} \\
\cline{2-15}
& Tokenizer & Detokenizer & \makecell{Token-Domain\\Model} & Total
& Tokenizer & Detokenizer & \makecell{Token-Domain\\Model} & Total
& Tokenizer & Ch. enc. & BP & \makecell{Token-Domain\\Processing}
& Detokenizer & Total \\
\hline

EEP-BP
& 26.06
& 57.86
& -- & 83.92
& 30.36
& 217.62
& -- & 247.98
& 7.11
& 0.58 & 3.68 & --
& 31.33
& 42.70 \\

EEP-PD
& \multirow{4}{*}{26.06}
& \multirow{4}{*}{57.86}
& 5.32 & 89.24
& \multirow{4}{*}{30.36}
& \multirow{4}{*}{217.62}
& 2.42 & 250.40
& \multirow{4}{*}{7.11}
& 0.58 & 3.68 & 1.79
& \multirow{4}{*}{31.33}
& 44.49 \\

FUEP-PD
& & & 5.32 & 89.24
& & & 2.42 & 250.40
& & 0.86 & 3.32 & 1.79
& & 44.41 \\

EEP-NSR
& & & 29.55 & 113.47
& & & 15.03 & 263.01
& & 0.58 & 3.68 & 3.44
& & 46.14 \\

FUEP-NSR
& & & 29.55 & 113.47
& & & 15.03 & 263.01
& & 0.86 & 3.32 & 3.44
& & 46.06 \\

\hline

DeepJSCC
& 26.06 & 57.86 & 54.94 & 138.86
& 30.36 & 217.62 & 29.01 & 276.99
& 7.11 & -- & -- & 6.97
& 31.09 & 45.17 \\

\hline

RUEP-PD
& \multirow{2}{*}{26.06}
& \multirow{2}{*}{57.86}
& \multirow{2}{*}{5.32}
& \multirow{2}{*}{89.24}
& \multirow{2}{*}{30.36}
& \multirow{2}{*}{217.62}
& \multirow{2}{*}{2.42}
& \multirow{2}{*}{250.40}
& \multirow{2}{*}{7.11}
& 0.77 & 2.76 & 1.79
& \multirow{2}{*}{31.33}
& 43.76 \\

GUEP-PD
& & & &
& & & &
& & 0.75 & 3.17 & 1.79
& & 44.15 \\

\hline

\textbf{Proposed}
& 26.06 & 57.86 & 5.32 & 89.24
& 30.36 & 215.30 & 4.15 & 249.80
& 7.11 & 0.60 & 6.45 & 3.04
& 29.83 & 47.03 \\

\hline
\end{tabular}
\end{adjustbox}
\endgroup
\vspace{-3mm}
\end{table*}

\section{Conclusion}
\label{sec:conclusion}
In this paper, we have proposed IC-TokComm, a wireless image token communication
framework based on an importance-ordered token representation.
For efficient token transmission, we have developed adaptive token grouping
and LDPC code-rate allocation to minimize the total coded-bit length under
position-dependent protection requirements. For reliable token reception,
AR-based contextual priors are incorporated into LDPC BP through extrinsic
token-factor messages, while AR-assisted iterative refinement with CRC
enables reliable prefix reconstruction. By coordinating importance-aware
protection with context-aware reception through a shared token order, the
proposed IC-TokComm framework improves both token recovery and image reconstruction.
Simulations on the ImageNet-1k validation set demonstrate lower rFID and TER
than the considered baselines while transmitting fewer coded bits.


\end{document}